\documentclass[conference,compsoc,letterpaper]{IEEEtran}
\usepackage[T1]{fontenc}
\usepackage{amsmath,amssymb}
\usepackage{booktabs,array,tabularx}
\newcolumntype{Y}{>{\raggedright\arraybackslash}X}
\newcolumntype{L}[1]{>{\raggedright\arraybackslash}p{#1}}
\usepackage{graphicx,xcolor}
\usepackage{microtype,needspace,cite,stfloats}
\usepackage[hidelinks]{hyperref}
\hypersetup{
  pdftitle={Beyond Payment Verification: A Lifecycle Relational Security Analysis of Agentic Payment Protocols},
  pdfauthor={Yihang Huang, Shengchen Ling, Yajin Zhou, Lei Wu, Cong Wang, Wei-Bin Lee}
}
\usepackage{xurl}
\newcommand{\caseid}[1]{\textbf{Case \##1}}
\newcommand{\paragraphlead}[1]{\par\smallskip\noindent\textbf{#1.}\enspace\ignorespaces}
\makeatletter
\newcommand\blfootnote[1]{%
  \begingroup
  \renewcommand\@makefntext[1]{\noindent #1}%
  \let\thefootnote\relax\footnotetext{#1}%
  \endgroup
}
\makeatother

\title{Beyond Payment Verification:\\
 A Lifecycle Relational Security Analysis of Agentic Payment Protocols}
\author{%
    \IEEEauthorblockN{%
        Yihang Huang\textsuperscript{1},
        Shengchen Ling\textsuperscript{2},
        Yajin Zhou\textsuperscript{3},
        Lei Wu\textsuperscript{1},
        Cong Wang\textsuperscript{2}, and
        Wei-Bin Lee\textsuperscript{4,5}%
    }\\[0.6ex]
    \IEEEauthorblockA{%
        \textsuperscript{1}Zhejiang University \quad
        \textsuperscript{2}City University of Hong Kong \quad
        \textsuperscript{3}The Chinese University of Hong Kong\\[0.3ex]
        \textsuperscript{4}Hon Hai Research Institute \quad
        \textsuperscript{5}Feng Chia University%
    }%
}

\begin{document}
\bstctlcite{paper_bibliography_control}
\maketitle
\pagestyle{plain}
\thispagestyle{plain}

\begin{abstract}
Agentic payment protocols let software agents purchase resources and services on users' behalf. Because authorization, payment verification, accounting, and service delivery are often split across separate components, a payment credential can pass local verification while the overall workflow still fails to protect either the user's authorization or the merchant's assets. We present \textsc{RelPay}, a relational security analysis framework for uncovering and diagnosing such failures across the payment lifecycle. \textsc{RelPay} organizes security requirements around authority, consumption, and recovery as 18 security invariants, and specifies which component must enforce each check against which authoritative state. Using relational probes, it verifies whether these guarantees hold when the same payment or entitlement is reused across changing calling contexts, enforcing SDKs, or execution schedules. Applying \textsc{RelPay} across seven agentic payment protocol families (x402, MPP, AP2, ACP, UCP, TAP, and Solana Pay) through specification review, source analysis, and targeted experiments, we uncover 22 security and interoperability findings. Representative cases include a verifier accepting unsigned delegation-reuse claims without checking the current claimant's authority, two SDKs sharing a backing store yet admitting the same transfer twice, and a funded channel collecting nothing for delivered service after the payer closes the channel and falls silent. Together, these findings show that securing agentic payments requires not only validating individual payment artifacts, but also enforcing relational guarantees at the right lifecycle boundaries.
\end{abstract}

\section{Introduction}
\label{sec:introduction}
\blfootnote{\textbf{Contact:} Yihang Huang (\texttt{22521304@zju.edu.cn}), Shengchen Ling (\texttt{shengling2-c@my.cityu.edu.hk}).\\[2pt]\textbf{Responsible Disclosure Notice:} We have completed responsible disclosure for all findings in this paper and are actively coordinating with the affected parties on remediation. To protect affected deployments, project-identifying details have been redacted in this version. The full, unredacted version will be updated on arXiv upon completion of coordinated disclosure.}

Agentic payment protocols allow software agents to pay for online
  services using authority delegated by a user. Instead of approving each
  purchase interactively, a user can grant standing authority through a
  payment mandate, a funded channel, or a subscription~\cite{ap2,mp_spec}.
  When the agent submits a request, separate merchant, verification, and
  settlement components check the payment evidence and decide whether to
  deliver service. Security therefore requires every purchase to stay
  within the user's authorized scope while ensuring that the merchant can
  collect payment for delivered work.

The distribution of these decisions matters when the user is absent
  and purchases recur without interactive approval. In the human-not-present
  mode of Google's Agent Payments Protocol (AP2), the user approves
  constraints in advance, and accepting components must enforce them on
  subsequent uses of the mandate without further user
  interaction~\cite{ap2}. In the Machine Payments Protocol (MPP), sessions,
  top-ups, and channels support metered service across repeated requests,
  where programmatic clients can rapidly replay credentials or abruptly
  stop sending requests~\cite{mp_spec}. Such multi-stage payment
  protocols have already seen substantial deployment. By late 2026,
  Coinbase x402 alone had processed over 138 million transactions on
  Base~\cite{chainalysis2026,visa_artemis2026,wang2026usenix,ling2026},
  while Cloudflare, Stripe, Google, and Visa ship production integrations
  or protocol standards spanning stages of an agentic
  purchase~\cite{lf_x402,stripe_x402,ap2,tap}.

\paragraphlead{Security problem}
  Across these stages, components must act on payment evidence produced
  elsewhere. Verifying a signature, mandate, or transfer establishes
  only a local fact about one artifact; whether it can safely authorize an
  action depends on the purchase's lifecycle context. First, a delegation or
  mandate may be valid on its own, yet an accepting server may fail to verify
  that the current caller or order terms match it. Second, a settled transfer
  remains valid evidence of payment even after it has been redeemed; without
  coordinated prior-use tracking across accepting components, the same
  transfer can trigger repeated credits or service deliveries. Third, a funded
  channel secures delivered service only if a component submits a timely claim;
  if the payer closes the channel and stops sending requests, a deployment that
  depends on further client traffic can leave delivered work unpaid. In each
  case, locally valid verification coexists with an end-to-end security failure.

\paragraphlead{Research questions}
    Prior analyses of agentic payments formulate core invariants and formal
    protocol models showing that purchases must match authorized terms and
    stay within permitted effects~\cite{ling2026,jiang2026}. However,
    determining whether real-world implementations preserve these
    guarantees faces three challenges. First, payment mechanisms are
    highly heterogeneous across protocols, spanning HTTP headers, JSON
    mandates, settled invoices, and on-chain channels. Second, failures
    emerge from cross-component interactions and execution history rather
    than isolated bugs in a single function. Third, component interfaces
    often leave enforcement responsibilities implicit. Determining whether
    an omitted check compromises the guarantee requires identifying whether
    a downstream component performs it. We address three research questions.

\begin{enumerate}
  \item \emph{RQ1:} What security conditions must agentic payments preserve
  across components and over time?
  \item \emph{RQ2:} How do implementations violate them?
  \item \emph{RQ3:} How should components share responsibility for enforcing
  these conditions?
\end{enumerate}

\paragraphlead{Our approach}
      To address these questions, we present \textsc{RelPay}, a relational
      security analysis framework for agentic payment protocols and
      implementations. \textsc{RelPay} first models lifecycle security around
      three relations: \emph{authority}, binding the current request and
      claimant to user consent and order terms; \emph{consumption}, limiting
      each payment unit to its permitted credit or service effect; and
      \emph{recovery}, ensuring delivered service remains backed by recoverable
      funds or authorized unsecured exposure. We organize these relations as
      18 security invariants. Building on them, \textsc{RelPay} derives
      \emph{relational probes} that test how a deployment handles the same
      payment evidence when the calling context, enforcing SDK, or execution
      history changes. Combined with specification and source review, these
      probes uncover stateful failures that single-request checks miss.
      Finally, \textsc{RelPay} specifies which component must enforce each
      check and against which authoritative state. This attribution
      distinguishes bugs inside an individual component from missing checks
      at component handoffs, and guides concrete enforcement designs across
      the payment lifecycle.

\paragraphlead{Empirical findings}
      We apply \textsc{RelPay} through specification and source review across
      seven protocol families alongside experiments on
      implementations. \textbf{We report 22 security and interoperability
      findings}, spanning implementation and deployment failures, conditional
      integration gaps, and three cross-SDK interoperability discrepancies.
      We privately disclosed all findings to the affected maintainers, and
      at least one maintainer has already merged remediation changes.

      Our experiments show concrete end-to-end impact across the payment
      lifecycle. For instance, a subscription verifier accepted unsigned claims on its
      delegation-reuse path, and a reference merchant approved a \$1 payment
      against a \$50 cart. Two SDKs sharing a backing store admitted the same
      transfer twice, a top-up handler credited one 200-unit settled
      invoice three times to inflate a 300-unit session balance to 900,
      and a funded channel collected
      nothing after the payer closed it and stopped sending requests. In every
      case, local cryptographic verification succeeded; security failed
      because a reuse branch dropped holder checks, accepting components did
      not share canonical consumption state, or deferred collection relied on
      continued client traffic.

\Needspace{6\baselineskip}
\paragraphlead{Contributions}
  \begin{itemize}
  \item \emph{Relational lifecycle framework (\emph{RQ1}).} We design
  \textsc{RelPay}, modeling authority, consumption, and recovery through
  18 security invariants across seven lifecycle stages and tying each
  guarantee to the component and state transition that enforces it.
  \item \emph{Relational probing and empirical findings (\emph{RQ2}).}
  Combining relational probes with specification and source review across
  seven protocol families, we uncover 22 security and interoperability
  findings spanning omitted holder and order checks, fragmented
  consumption state, and client-dependent channel collection after
  closure.
  \item \emph{Component security responsibilities and mitigations
  (\emph{RQ3}).} We show how ambiguous component handoffs cause critical
  checks to be dropped, and propose concrete enforcement designs for
  holder authorization, canonical shared redemption, atomic credit
  accounting, and client-independent channel recovery.
  \end{itemize}

\paragraphlead{Organization}
  Section~\ref{sec:background} reviews agentic payment workflows and prior
  analyses. Section~\ref{sec:model} presents the \textsc{RelPay} lifecycle
  framework and security invariants. Section~\ref{sec:findings}
  details our relational probes and empirical findings.
  Section~\ref{sec:discussion} derives component responsibilities and
  mitigation designs. Section~\ref{sec:scope} discusses broader
  implications for protocol design, deployment trade-offs, and study
  limitations. Section~\ref{sec:conclusion} concludes.

\section{Background and Related Work}
  \label{sec:background}

\subsection{Payment Workflow}
In a delegated purchase, a user authorizes an agent to act within a
  defined scope, the agent requests goods or services, and the merchant
  decides whether to fulfill the request. Across this workflow, a mandate
  or delegation defines purchase authority, an order fixes the requested
  items and price, and payment evidence attests that funds have been
  transferred or reserved~\cite{ap2,acp,mp_spec}. Accepting components
  verify this evidence against policy before settlement records value on
  the payment rail, accounting updates spendable balances, and delivery
  releases the service. Because these transitions can occur at different
  times, a funded session or channel may deliver service immediately while
  deferring on-chain collection until a later claim is submitted.
  A signed cumulative voucher records the payer's authorized total
  against the funds held in the channel deposit.

\begin{figure}[t]
  \centering
  \includegraphics[width=\columnwidth]{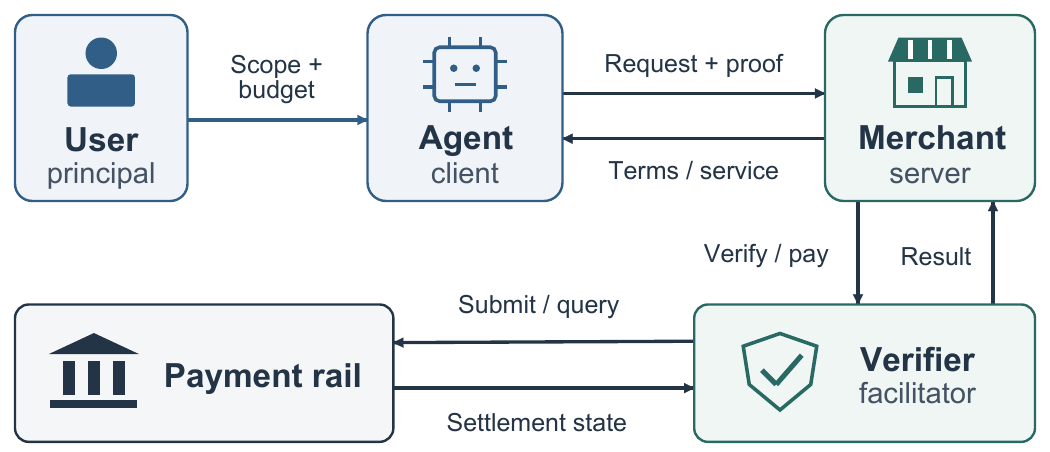}
  \caption{Participants in a delegated purchase. The user grants the agent
  a scope and budget, after which the agent obtains payment terms and
  submits payment evidence. Before delivering service, the merchant checks
  that evidence directly or through a verifier that submits or queries
  settlement on the payment rail.}
  \label{fig:payment-overview}
\end{figure}

Figure~\ref{fig:payment-overview} illustrates a typical
  payment-before-delivery workflow. The user grants scoped authority and a
  budget to the agent (via a consent interface or wallet). The agent
  requests a resource, receives the merchant's payment terms, and submits
  payment credentials or proof. The merchant then relies on a verifier or
  facilitator to validate the credential and query or submit settlement on
  the payment rail before delivering the service~\cite{x402,mp_spec,ap2}.

\subsection{Protocol Landscape}
The seven protocol families address complementary parts of this workflow.
  Payment-layer protocols negotiate transfers over settlement rails,
  whereas commerce-layer protocols govern purchase mandates and agent
  authentication for delegated requests.

At the payment and settlement layer, x402 embeds payment challenges and
  proofs into HTTP headers, often relying on ERC-3009 signed transfer
  authorizations to bind transfer parameters and consume authorization
  nonces~\cite{x402,eip3009}.
  MPP exchanges challenges, credentials, and receipts supporting
  one-time charges, payment channels,
  subscriptions, and balance top-ups~\cite{mp_spec}. Solana Pay
  specifies wallet transaction requests and transfer links~\cite{solanapay}.
  Accepting applications use these proofs to credit accounts or release
  resources.

  At the commerce and authentication layer, AP2 binds purchases to signed
  cart and payment mandates, while the
  Agentic Commerce Protocol (ACP) coordinates checkout sessions, orders,
  and delegated payment tokens~\cite{ap2,acp}. The Universal Commerce
  Protocol (UCP) negotiates merchant capabilities and constraints, and the
  Trusted Agent Protocol (TAP) authenticates agent HTTP
  requests~\cite{ucp,tap}. Because request authentication identifies only
  the calling agent, the accepting service must still enforce user
  mandates, order terms, and payment consumption policies.

\subsection{Prior Security Analyses}
  Coordinating payment and application state across multiple parties is a
  long-standing security problem. Early web and mobile payment studies
  show that inconsistent state between merchants and third-party cashiers
  enables underpayment and free shopping~\cite{wang2011,sun2014,yang2017,lou2021}.
  In database-backed web applications, Warszawski and Bailis demonstrate
  that concurrent requests can exploit weak transaction isolation to
  double-spend balances or gift cards~\cite{warszawski2017}. In blockchain
  payment channels, prior work recognizes that an offline payee can miss
  dispute deadlines, motivating watchtowers that submit claims on
  the payee's behalf~\cite{mccorry2019,avarikioti2020}. Agentic payments inherit these hazards and add standing delegations,
  multi-SDK redemption, and micropayment sessions.

Recent studies have begun to examine the security of agentic payment
  protocols, primarily focusing on x402. Wang et al.\ study third-party
  x402 facilitators in the wild, defining eight facilitator rules and
  using black-box testing across 15 deployments to uncover free-shopping,
  asset-theft, service-denial, and gas-abuse risks~\cite{wang2026usenix}.
  Li et al.\ present five attacks on x402 spanning discovery manipulation,
  settlement preemption, payment replay, and proxy caching~\cite{li2026five},
  while Ling et al.\ analyze x402 against five invariants across protocol,
  SDK, and deployment layers~\cite{ling2026}. Moving beyond a single
  protocol, Jiang et al.\ formalize four protocols (x402, MPP, ACP, and
  AP2) in the Tamarin prover around a lifecycle model and 18 security
  principles, pairing formal counterexamples with implementation
  witnesses~\cite{jiang2026}.

  Whereas prior analyses focus either on a single
  protocol~\cite{wang2026usenix,li2026five,ling2026} or on formal trace
  properties over source-mapped specification models~\cite{jiang2026},
  \textsc{RelPay} examines how real-world implementations enforce
  relational guarantees across component boundaries and over time.
  Rather than stopping at specification-level validity or
  single-implementation retries, it evaluates whether separate components
  agree on claimant authority, canonical payment consumption state, and
  client-independent recovery paths under realistic execution schedules.
  Section~\ref{sec:model} formalizes these conditions, and
  Appendix~\ref{app:catalogue} maps our invariants to prior properties.

\section{\textsc{RelPay}: Lifecycle Analysis Framework}
  \label{sec:model}
  \textsc{RelPay} follows payment evidence to the decisions that authorize
  a request, consume its payment, or collect for delivered service.
  We use these decision points to derive 18 security invariants that apply
  across the payment lifecycle.

\subsection{System Setting}
  Building on the workflow in Section~\ref{sec:background}, \textsc{RelPay}
  separates logical payment roles from the software components that
  implement them. A wallet or authorization provider enforces user consent
  through credential issuance, allowance limits, or signing, which is
  logically distinct from the agent's request selection. A state store
  retains application state such as orders, account balances, and
  consumed-payment records. In practice, one component may combine several
  roles (e.g., an agent with an embedded wallet), while multiple
  independent SDKs or services may perform the same verification or
  accounting role for a single merchant. An accepting component must
  therefore bind incoming evidence to the specific state transition it
  approves.

\begin{figure*}[t]
\centering
\includegraphics[width=\textwidth]{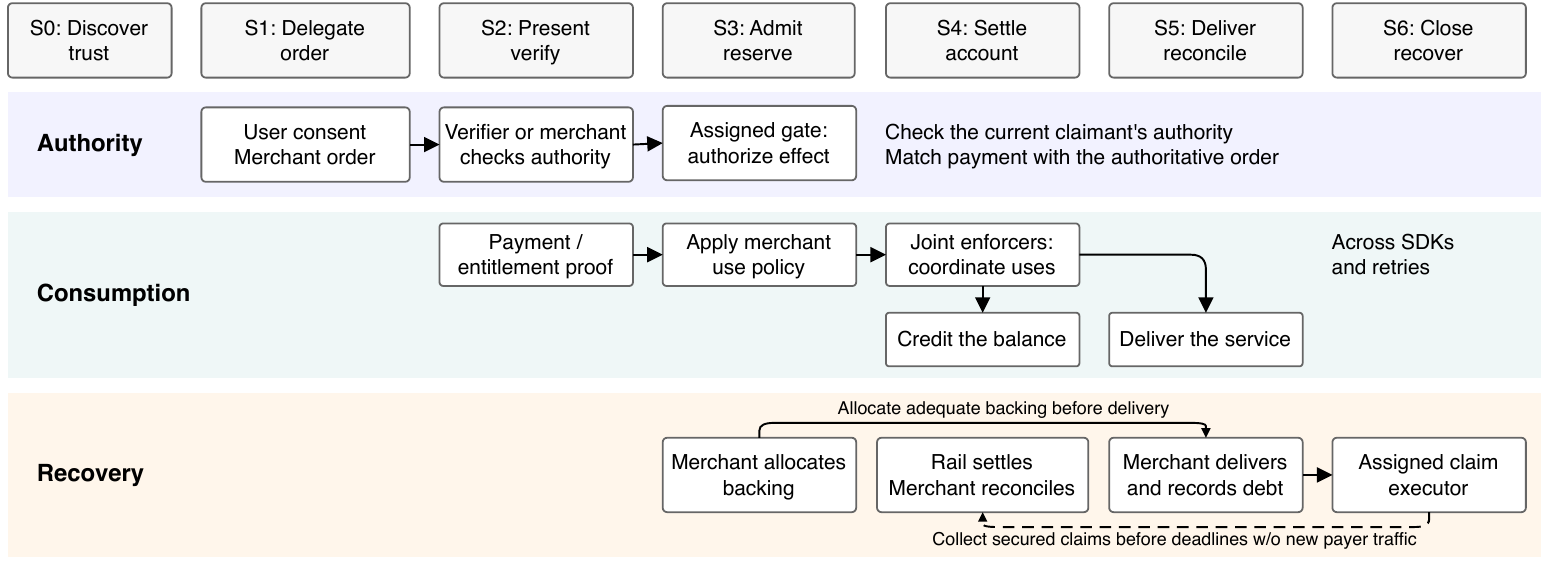}
\caption{Responsibilities for authority, consumption, and recovery across
lifecycle stages S0\textendash{}S6. Arrows show dependencies, including
deferred collection, and the consumption row branches by policy-governed
effect.}
\label{fig:lifecycle-relations}
\end{figure*}

We organize the payment lifecycle into seven logical stages covering
discovery and trust (S0), intent, order, and delegation (S1), request
validation (S2), admission and reservation (S3), settlement and accounting
(S4), delivery and reconciliation (S5), and close or recovery (S6).
Rather than enforcing a rigid message order, these stages mark
responsibilities that may recur, overlap, or reorder across protocols.
For example, a charge may settle before delivery, whereas a funded session
defers collection until after service. Figure~\ref{fig:lifecycle-relations}
illustrates how the three relations span S0\textendash{}S6, and
Table~\ref{tab:invariants} lists \textsc{RelPay}'s 18 common security
invariants alongside their primary stage.

\paragraphlead{Threat model}
An adversarial client can replay payment evidence, modify request fields,
switch among reachable implementations, or stop sending requests. A
compromised delegated agent can similarly alter purchase associations and
amounts within whatever credentials or signing interfaces it has been
granted, and may submit requests outside its user mandate. However,
compromising the agent alone does not bypass independent access controls
governing fresh user consent, credential issuance, wallet signing, or
allowance updates; any additional adversary capability is stated explicitly
in the corresponding case. We assume secure cryptographic primitives and
no arbitrary attacker control over trusted order state, shared stores, or
another user's keys, while assessing transport interception and output
injection where network settings and reachable inputs permit them.

\paragraphlead{Trust assumptions}
For each deployment, we explicitly fix the trusted identities, verification
results, confirmation and finality policy, and any authorized unsecured
credit. Trusted accepting components are responsible for enforcing mandate
limits against an untrusted or compromised agent, and we evaluate
facilitator misbehavior whenever the deployment contract requires
resilience to it.

\paragraphlead{Component responsibilities}
  A security invariant is a policy-scoped condition that must hold across
  all relevant executions. Its guarantee may derive from a protocol
  specification, an SDK interface, or a deployment policy. For each
  invariant, \textsc{RelPay} identifies both the authoritative source of
  truth (e.g., user consent or merchant order terms) and the component
  responsible for enforcing the check before a charge, balance update, or
  service delivery takes effect.

\subsection{Authorization at the Acceptance Boundary}
  Approving an access grant, balance credit, or service execution changes a
  party's rights or assets. Before approving such a transition, the
  accepting component must establish the following conditions.

\emph{Claimant authority (I5).} Holding a reference to an existing
  entitlement is distinct from having authority to exercise it. Where a
  policy requires holder binding, the accepting component must verify
  control of the entitled subject or a valid delegation and enforce its
  permissions, spending limits, and transfer rights; bearer possession
  suffices only within a bearer credential's declared scope.

\emph{Scope and consent continuity (I2, I3).} Each request must bind to
  its authenticated scope through signed fields, a verified digest, or
  trusted state (I3). Consented purchase terms must remain
  intact through fulfillment unless modified under fresh user consent or
  a preapproved policy rule (I2).

\emph{Order correspondence (I4).} Because a valid payment instruction
  may specify a different amount or recipient than the purchase being
  fulfilled, the component approving the order must verify that the
  authenticated payment terms match the authoritative cart or order after
  accounting for any authorized discounts or substitutions.

\emph{Validity across execution paths (I6, I7).} Authorization evidence
  must be checked for valid time fields, activation, and expiry at use
  (I6). All acceptance paths must enforce the required checks and fail
  closed on verification errors (I7). A cached decision can substitute
  for a check only while it remains valid for the current request.

\emph{Consistent interpretation (I8).} Components applying those checks
  must agree on the meaning of the evidence, including field encodings,
  units, protocol versions, and the semantics of critical extensions.

\begin{table*}[!t]
\centering\small
\setlength{\tabcolsep}{4pt}
\renewcommand{\arraystretch}{1.10}
\caption{The 18 common security invariants under the applicable policy.
The stage indicates where each invariant is primarily enforced. Superscripts denote
economic properties (E), enforcement conditions (C), and supporting security conditions (S).}
\label{tab:invariants}
\begin{tabularx}{\textwidth}{@{}L{.043\textwidth}L{.05\textwidth}L{.28\textwidth}Y@{}}
\toprule
ID & Stage & Security invariant & Requirement \\
\midrule
I1 & S0 & Counterparty authenticity\textsuperscript{S} & Bind trusted keys and endpoints to the intended counterparty. \\
I2 & S0 & Continuity of consented terms\textsuperscript{E} & Honor consented terms through fulfillment and authorize any changes. \\
I3 & S1 & Authorization scope\textsuperscript{E} & Bind each request to its authenticated scope. \\
I4 & S1 & Authoritative order consistency\textsuperscript{E} & Match payment terms to the authoritative order and payer authorization. \\
I5 & S1 & Holder and delegation authority\textsuperscript{E} & Verify the claimant's authority for the requested action. \\
I6 & S2 & Temporal validity\textsuperscript{C} & Accept evidence only during its validity period. \\
I7 & S2 & Complete fail-closed verification\textsuperscript{C} & Enforce all required checks on every acceptance path and fail closed. \\
I8 & S2 & Consistent interpretation\textsuperscript{C} & Interpret security-relevant fields consistently and reject ambiguity. \\
I9 & S2 & Sensitive-artifact confidentiality\textsuperscript{S} & Protect sensitive payment artifacts from unauthorized disclosure. \\
I10 & S3 & Fee-sponsor authority\textsuperscript{E} & Sponsor only authorized operations and fees. \\
I11 & S3 & Payment backing before delivery\textsuperscript{E} & Maintain sufficient backing for delivery and unpaid service. \\
I12 & S3 & Budget and metering conservation\textsuperscript{E} & Keep usage within authorized budgets and meter it as agreed. \\
I13 & S3 & Bounded admission cost\textsuperscript{S} & Bound the cost of processing untrusted inputs. \\
I14 & S4 & Effect limit per economic unit\textsuperscript{E} & Limit fresh effects per economic unit to the number the policy allows. \\
I15 & S5 & Partial-failure handling\textsuperscript{C} & Record and handle suspected or confirmed partial completion. \\
I16 & S5 & Payment/result correspondence\textsuperscript{E} & Match receipts to the authorized order, payment, and required outcome. \\
I17 & S5 & Output interpretation boundaries\textsuperscript{S} & Prevent interpreters from treating untrusted output data as instructions. \\
I18 & S6 & Lifecycle and recovery enforcement\textsuperscript{C} & Enforce lifecycle permissions and keep recovery paths operational. \\
\bottomrule
\end{tabularx}
\end{table*}

\subsection{Consumption Semantics}
Because the same evidence can satisfy authorization checks on multiple
requests, a consumption policy specifies how often those requests may
change state. Consuming a redemption entitlement, crediting a prepaid
balance, debiting that balance, and executing a service are distinct
transitions, and the policy determines which economic unit each
transition consumes. A \emph{fresh effect} is a new state
change counted under that policy, such as an entitlement redemption,
balance increment, or job execution, whereas returning a stored
result on retry leaves the count unchanged.

Before running a consumption probe, we fix three parameters from the
deployment policy and ledger semantics. A policy domain $D$ defines the
entitlement and the set of components jointly enforcing it; a boundary
$\kappa$ identifies the specific state transition being counted (such as
single-use admission, balance credit, or service delivery); and $q$
identifies one consumable economic unit based on authoritative payment or
ledger facts, such as a transfer's network, transaction, and event
identifiers. For instance, when two SDKs jointly enforce a single-use
transfer policy over a shared store, $D$ is the merchant's shared
redemption domain, $\kappa$ is the acceptance transition, and $q$ is the
underlying transfer. In practice, implementations often track prior use
through internal store keys or namespace prefixes, so a probe tests
whether those keys actually correspond to the same economic unit $q$
across all accepting paths.

Let $N_{D,\kappa}(q;\tau)$ count the fresh effects attributed to $q$ in
an execution trace $\tau$, within the fixed domain $D$ and boundary
$\kappa$. Each occurrence is counted separately, including repeated
transitions with identical inputs. A single-use entitlement requires
every finite execution trace to satisfy

\begin{equation}
N_{D,\kappa}(q;\tau)\leq1.
\label{eq:single-use}
\end{equation}

Equation~\eqref{eq:single-use} governs the specific effect boundary
  $\kappa$ under test (I14). Under a single-use admission policy, two
  accepted redemptions already violate the bound, whereas if consumption
  is enforced at a downstream accounting gate, repeated stateless
  signature checks leave $N_{D,\kappa}$ unchanged. Similarly, a balance
  top-up and subsequent service calls operate at separate boundaries.
  The top-up may credit the balance at most once, while each later job
  consumes its own tracked debit, and reusable subscriptions follow their
  declared multi-use policy.

When multiple implementations share one domain, preserving the bound
  across every eligible path requires compatible payment identities,
  coordinated decisions, or exclusive unit ownership. Atomic store
  insertion protects only a single cache key, so the deployment must
  still map that key canonically to the economic unit $q$ while enforcing
  resource binding as a separate authorization check. Across retries and
  partial failures, protocols must maintain the same bound through
  coordinated state or idempotent execution. Related conservation checks
  require concurrency-safe reservations for shared spending limits (I12)
  and authorization checks ensuring that fee sponsors cover only
  permitted operations and fees (I10).

\subsection{Recoverable Backing}
Whereas payment collected before delivery covers the corresponding
service immediately, permitting delivery before collection creates an
outstanding receivable that must remain backed by recoverable secured
value or explicitly authorized unsecured exposure. Whether secured funds
are truly recoverable depends on the channel balance, retained claim
evidence, and an execution path capable of meeting the rail's timing
rules.

For a set of merchant receivables at time $t$, let $C(t)$ denote the
value of unpaid delivered service, $R(t)$ the recoverable secured value
allocated to those receivables, and $B(t)$ their authorized unsecured
exposure, all expressed in the same unit of account with each backing
unit allocated at most once. Coverage must hold after every transition
that changes the debt or its backing, including delivery, channel close,
and withdrawal.
  
\begin{equation}
  C(t)\leq R(t)+B(t).
  \label{eq:backing}
\end{equation}

A delivery transition is admitted only if its resulting liability
  remains covered (I11), and collection reduces $C(t)$ upon
  reconciliation. $R(t)$ counts only claims supported by
  retained evidence and a recovery path that operates independently of
  adversarial client traffic. Maintaining that recovery path across
  lifecycle transitions is required by I18. For a deadline-based channel,
  qualifying funds in $R(t)$ requires retaining the highest redeemable
  voucher, detecting on-chain close events without relying on new payer
  requests, and assigning a funded executor to submit the claim on chain.
  Payer-facing resolution of partial failures and receipts is assessed
  separately through I15 and I16. I18 also applies to other lifecycle
  changes promised by the protocol or deployment, including cancellation
  and revocation.

Under the stated delay assumptions, the recovery schedule must leave
enough time for close detection, claim submission, and rail inclusion or
finality before the claim deadline. If no independent recovery path
exists at admission, backing can already be insufficient upon the first
delivery, and a subsequent withdrawal realizes that loss; likewise, if
an established recovery path later fails, coverage must be reassessed
immediately.

\subsection{Constructing Security Invariants}
  To operationalize the three lifecycle relations,
  Table~\ref{tab:invariants} separates our 18 invariants into economic
  properties (permitted financial and service outcomes), enforcement
  conditions (the checks and state transitions that preserve them), and
  supporting conditions (protections for payment evidence and the
  execution environment). The catalogue draws on prior payment analyses
  alongside web and token
  standards~\cite{ling2026,jiang2026,rfc6750,rfc9110,rfc8785,rfc3339}.
  Appendix~\ref{app:catalogue} details the 15 protocol and implementation
  refinements (R01\textendash{}R15) and maps our invariants to prior
  properties.

\paragraphlead{From guarantees to probes}
  To test a deployment against an invariant, we first identify the
  protected state transition, the authoritative fact that governs it, and
  the component responsible for enforcement, then express the expected
  relation using our authorization rules or Equations~\eqref{eq:single-use}
  and~\eqref{eq:backing}. Each relational probe keeps the payment or
  entitlement evidence fixed while altering one contextual
  dimension. For example, a holder-binding probe (I5, I7) submits an
  existing delegation without holder proof; a consumption probe
  (I14) replays or switches SDKs for the same $(D,\kappa,q)$; and a
  recovery probe (I11, I18) closes the channel and halts traffic
  to test collection before the deadline.

\paragraphlead{Supporting security conditions}
Economic guarantees also depend on trustworthy evidence and a secure
execution environment. Specifically, counterparty authentication (I1)
underpins both authority and payment verification, while confidentiality
(I9) protects credentials~\cite{rfc6750}, keys, and paid content in
transit and in stored logs. In addition, admission resource bounds
(I13)~\cite{resource_security} and context-sensitive output encoding
(I17)~\cite{output_encoding} protect the runtime when admitting
untrusted requests and rendering responses.

\Needspace{6\baselineskip}
\section{Security Analysis}
\label{sec:findings}
Building on the \textsc{RelPay} model, we next examine how real
implementations violate authority, consumption, and recovery guarantees
(RQ2), identifying for each case the responsible component and the
observable decision or effect that tests the invariant.
\subsection{Study Design}
\label{sec:methodology}

\paragraphlead{Corpus selection}
We study seven protocol families covering diverse authorization models,
payment mechanisms, and lifecycle responsibilities, prioritizing
maintainer-published specifications, reference SDKs, and examples
alongside selected third-party integrations. These implementations span
multiple programming languages and expose concrete verification,
accounting, delivery, and recovery paths for review. Appendix~\ref{app:artifact}
summarizes the experimental conditions for the principal cases, and
Appendix~\ref{app:coverage} summarizes the broader study coverage by
functional scope.

\paragraphlead{Analysis procedure}
Combining specification and source review with controlled experiments,
we locate each security-relevant decision across stages
S0\textendash{}S6, identify the component responsible for enforcing the
applicable invariant, and instantiate the corresponding protocol and
implementation refinements (R01\textendash{}R15 in
Appendix~\ref{app:catalogue}). Whenever inspection reveals an omitted
check on a reuse branch, incompatible state across SDKs, or an implicit
handoff between components, we formulate a testable hypothesis describing
how a controlled input or schedule change alters the resulting decision
or economic effect.

\begin{table*}[!t]
\centering\footnotesize
\setlength{\tabcolsep}{4pt}
\renewcommand{\arraystretch}{1.08}
\caption{Catalogue of 22 findings. Bold case numbers denote the six
principal experimental cases. The scope column lists the applicable
invariants (Table~\ref{tab:invariants}), refinements
(R01\textendash{}R15 in Appendix~\ref{app:catalogue}), and observation
boundary.}
\label{tab:additional-findings}
\label{tab:cases}
\label{tab:cases-supporting}
\begin{tabularx}{\textwidth}{@{}L{.045\textwidth}L{.195\textwidth}YL{.220\textwidth}@{}}
\toprule
Case & Assessed component & Finding & Invariants / scope \\
\midrule
\multicolumn{4}{@{}l}{\textbf{A. Authorization context and holder identity (4)}}\\*
\textbf{\#1} & Subscription verifier & Delegation reuse omits current holder proof. & I5/I7, R08; I3 related \\
\#7 & Credential manager & Controlled sequences expose owner/transaction association ambiguity. & I5, R03; I3 related \\
\#8 & Mandate verifier & The verifier accepts an issuer key introduced through a participant certificate without certificate-issuing authority. & I1/I7, R06; SDK mandate verification \\
\#9 & Custom resource integration & Different resources yield the same challenge ID when their authenticated inputs are identical. & I3, R07; challenge identity comparison \\
\midrule
\multicolumn{4}{@{}l}{\textbf{B. Authoritative amount and order consistency (2)}}\\*
\textbf{\#2} & Reference merchant handler & Payment amount is not compared with the authoritative cart total. & I4, R02; exact-price policy \\
\#10 & Reference checkout integration & Local allowance enforcement does not compare the cart total. & I4/I5, R01; delegation policy \\
\midrule
\multicolumn{4}{@{}l}{\textbf{C. Single-use consumption and shared accounting (4)}}\\*
\textbf{\#3} & Two SDKs in one redemption domain & Distinct consumption records admit one transfer twice. & I14; joint single-use policy \\
\textbf{\#4} & Top-up handler & One settled top-up is credited repeatedly without prior-use checks. & I14, R11; balance top-up accounting \\
\textbf{\#5} & Service admission handler & Certain credential and store configurations permit repeated admission. & I14; single-use service admission \\
\#11 & Payment verifier and test integration & The verifier repeatedly accepts one proof, and the test integration delivers on each acceptance. & I14; single-use delivery in the integration \\
\midrule
\multicolumn{4}{@{}l}{\textbf{D. Settlement claims and delivery gates (1)}}\\*
\#12 & Delegated settlement integration & Delivery based on facilitator success can occur without corresponding ledger settlement. & I11, R13; facilitator trust boundary \\
\midrule
\multicolumn{4}{@{}l}{\textbf{E. Lifecycle and cancellation (2)}}\\*
\textbf{\#6} & Funded channel deployment & No collection during silent close and final withdrawal. & I11/I18, R14; deferred channel recovery \\
\#13 & Subscription interface & Revocation readers exist, but no explicit cancellation writer is found. & I18, R15; cancellation policy \\
\midrule
\multicolumn{4}{@{}l}{\textbf{F. Verification, encoding, and confidentiality (9)}}\\*
\#14 & Sample mobile application & Cleartext is permitted and full payment-payload logging is present. & I9; confidentiality policy \\
\#15 & Draft challenge encoding & Packed encoding is ambiguous for supplied variable-field pairs. & I8, R07; I3 related \\
\#16 & Payment-page renderer & Supplied metadata breaks the enclosing script output boundary. & I17; HTML script output boundary \\
\#17 & Message handler & The bearer-authenticated handler omits its optional message verifier. & I7; signature-policy contract \\
\#18 & Reference role sample & The role sample returns fixed success without checking user authorization. & I7, R06; reference sample behavior \\
\#19 & Wallet verification fallback & A fallback branch returns success after signature validation fails when an auxiliary check is disabled. & I7, R10; fallback control-flow analysis \\
\#20 & Challenge issuance & The SDKs accept different expiry-date representations. & I6/I8; issuance interoperability \\
\#21 & Challenge issuance & The SDKs accept different opaque and metadata field types. & I8; issuance interoperability \\
\#22 & Challenge identity & Equivalent numeric values produce different challenge identifiers. & I8, R07; identity interoperability \\
\bottomrule
\end{tabularx}
\end{table*}

\paragraphlead{Relational probes}
For each experimental case, we specify the target invariant, hypothesis,
controlled change, outcome, and causal mechanism.
Relational probes vary one of three dimensions for any given comparison.
\begin{itemize}
  \item \emph{Authorization association.} Vary the claimant, order, or
  payment instruction while preserving the entitlement or authoritative order.
  \item \emph{Enforcer substitution.} Use the same payment in a different
  implementation within the same declared consumption domain and under
  the same policy.
  \item \emph{Execution history.} Repeat evidence or alter failure and
  recovery schedules while preserving the facts about the underlying payment.
\end{itemize}
As in metamorphic testing~\cite{segura2016}, each probe compares related
executions, and the invariant under test supplies the expected relation
between them, such as at most one acceptance across enforcers.
Baseline controls establish the expected result at the tested boundary.
Specification and source investigations use the same guarantee and
responsibility analysis at their respective observation boundaries.

\subsection{Findings Overview}
\label{sec:results-accounting}
Our six principal cases trace payment and entitlement evidence across
three lifecycle questions, examining whether an artifact authorizes the
current claimant or order (Cases~\#1 and~\#2), whether repeated
submissions trigger fresh redemptions, credits, or service deliveries
(Cases~\#3\textendash{}\#5), and whether a deployment collects owed value
after a funded channel closes (Case~\#6). Table~\ref{tab:cases}
catalogues all 22 security and interoperability findings by failure
mechanism, covering concrete implementation failures, conditional
integration findings, and three cross-SDK interoperability discrepancies
(Cases~\#20\textendash{}\#22).

These principal cases rely only on realistic client capabilities. In
Case~\#1, the claimant knows a public subscriber identifier without
holding the subscriber's signing key. In Cases~\#3 and~\#4, the payer
simply resubmits its own valid payment evidence, and in Case~\#6, the
payer exercises unilateral channel closure and sends no further requests.

To avoid double-counting, we group findings by their underlying defect
or cross-component interaction. Repeated credits along one accounting
path therefore count once (Case~\#4) and two SDKs failing jointly over a
shared store count as one combined finding (Case~\#3), whereas analogous
check omissions in independent implementations are counted separately
(Cases~\#17 and~\#18). Finally, the three interoperability findings
(Cases~\#20\textendash{}\#22) compare the same pair of SDKs on expiry
parsing, metadata typing, and numeric challenge identity.

\paragraphlead{Coverage beyond the numbered cases}
In addition to the 22 findings, our baseline matching-price checkout
control in Case~\#2 (Section~\ref{sec:amount}) verifies normal receipt
issuance when payment terms match the order (I16). Our specification and
source reviews also cover continuity of consented terms (I2),
fee-sponsor permissions (I10), budget and metering limits (I12), bounds
on admission cost (I13), and reconciliation after callback failures
(I15), informing the protocol refinements in
Appendix~\ref{app:catalogue}.

\subsection{Authority at Acceptance}
\label{sec:context}
\label{sec:amount}
Case~\#1 examines claimant authentication when a verifier reuses a
stored delegation. Case~\#2 examines whether the merchant compares the
payment instruction with the authenticated order before approving checkout.

\subsubsection{\caseid{1}: Holder authorization on delegation reuse}
A subscription verifier can reuse a stored delegation linking an
entitlement to a holder. Under the tested nontransferable policy, the
verifier must establish the current claimant's authority on each use.

On the activation path for a new delegation, the verifier broadcasts
the activation transaction to the payment rail, which validates the
required subscriber signatures. On the reuse path, however, after validating the request challenge, the
verifier looks up existing delegation state using a subscriber identifier
supplied in the request, which is publicly readable from the stored
delegation on the ledger. Once a matching delegation is found, the
verifier skips transaction broadcast (thereby bypassing rail signature
checks) and returns a success receipt without validating any signature
from the current claimant. We observed verifier acceptance and resource
generation in the test integration (I5/I7, R08).

\paragraphlead{Holder verification controls}
With a matching delegation present, a controlled verifier test accepted
the correctly signed baseline as well as claims with incorrect or
missing holder proof, while rejecting an invalid challenge. Challenge
authentication therefore remained active on the reuse path, and when no
matching delegation existed, the broadcast path governed rejection,
isolating the missing holder check to the reuse branch.

\subsubsection{\caseid{2}: Checkout approval with a mismatched payment amount}
A reference merchant handler uses a stored cart as the authoritative
order. Under its exact-price policy, the approving component must
match the payment to the order identity, amount, currency, and payee.

\paragraphlead{Experimental controls}
We held the stored cart total at \$50 and exercised the handler with a
test processor. The handler issued success receipts both for a matching
\$50 payment instruction and for a \$1 instruction below the cart total.
When the checkout authorization was absent, it rejected the request
before calling the processor.

\paragraphlead{Fulfillment approval}
Issuing a success receipt for the lower payment violates the exact-price
policy (I4, R02) and allows a downstream fulfillment component relying on
that receipt to release the order. The merchant's approval gate must
therefore bind the processor's result to the authoritative cart before
approving fulfillment.

\subsection{Consumption of Payment Value}
\label{sec:consumption}
Once a request is authorized, the application still has to account
for prior use of the payment. The following cases examine the state
that governs redemption, balance credit, and service execution.

\subsubsection{\caseid{3}: Duplicate acceptance across SDKs}
We configured two SDKs over one shared redemption store to enforce a
single-use policy within a single merchant domain. Although the first SDK
accepted a testnet transfer and rejected its replay, the second SDK
accepted the exact same transfer.

Both SDKs derived a stable identity from the transfer, but each
hard-coded a distinct internal namespace in the shared store. Those
internal namespaces remained separate even when a common configurable
prefix was applied. Atomic insertion therefore succeeded once per
record, allowing sequential submissions to trigger duplicate acceptance
without requiring concurrency or a race condition.

\begin{figure}[t]
\centering
\includegraphics[width=\columnwidth]{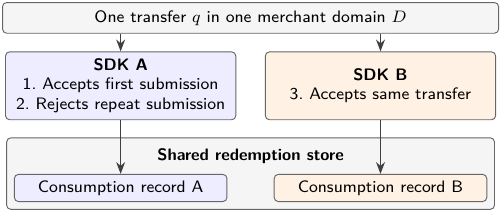}
\caption{Duplicate acceptance in Case \#3 across two SDKs sharing one
redemption store within a single merchant domain. Separate internal
records allow both SDKs to accept the same transfer $q$.}
\label{fig:shared-consumption}
\end{figure}

Figure~\ref{fig:shared-consumption} shows the decisions. With $D$,
$\kappa$, and $q$ fixed, two acceptances give
$N_{D,\kappa}(q;\tau)=2$, violating Equation~\eqref{eq:single-use} at
the verification boundary (I14).

In a control testing a canonical consumption key directly at the store
layer, the second insertion failed within the shared domain, while a
separate-domain control continued to preserve independent records across
distinct merchants.

\subsubsection{\caseid{4}: Repeated credit from a settled invoice}
A top-up handler converts a settled invoice into spendable session
balance. In our test, the session began with 300 units. Submitting a
200-unit settled top-up credential raised the balance to 500, and two
replays raised it to 700 and then 900, adding 400 units beyond the
intended credit. The fixture supplied the same settled result each time.

\begin{table}[!t]
\centering\footnotesize
\setlength{\tabcolsep}{3pt}
\renewcommand{\arraystretch}{1.12}
\caption{Replay behavior in Case \#5 by credential representation and store configuration.}
\label{tab:replay-matrix}
\begin{tabularx}{\columnwidth}{@{}L{.32\columnwidth}>{\centering\arraybackslash}p{.13\columnwidth}>{\centering\arraybackslash}X>{\centering\arraybackslash}p{.24\columnwidth}@{}}
\toprule
Representation & Store & Replay HTTP & Fresh effects \\
\midrule
Representation A & On & $200\times4$ & 5 \\
Representation A & Off & $500\times4$ & 1 \\
Representation B & On & $500\times4$ & 1 \\
Representation B & Off & $200\times4$ & 5 \\
\bottomrule
\end{tabularx}
\par\smallskip
\raggedright\footnotesize
\textit{Note:} Every initial request returns HTTP 200. Fresh effects
include the initial request. Cached success and fresh execution are
counted separately. HTTP 500 records an uncaught verification exception
in the fixture.
\end{table}

The handler credited settled invoices without a prior-use check. The
three increments give $N_{D,\kappa}(q;\tau)=3$ for invoice $q$ at the
accounting boundary (I14, R11).

Section~\ref{sec:consumption-repair} describes a transactional design for
recording invoice consumption and balance credit.

\subsubsection{\caseid{5}: Replay across credential paths}
We varied both the credential representation and whether the consumption
store was enabled while holding the underlying transfer and single-use
policy fixed. The handler accepts two credential formats for the same
payment, where Representation~A carries a payment payload submitted
through the rail path and Representation~B carries a reference to an
already-settled transfer. Table~\ref{tab:replay-matrix} summarizes the
four configurations, each consisting of one initial request followed by
four replays. Two configurations produced four additional service
effects on replay, whereas the other two stopped at verification
exceptions (surfaced as HTTP 500 in the fixture).

Source review explained why toggling the store inverted the outcome
across the two formats. When the store is enabled, the initial request
records a reservation entry. On Representation~A, hitting that existing
reservation caused the verifier to retrieve and return the original
settlement receipt as success, which the handler mistook for a fresh
service authorization, whereas disabling the store sent replays through
the normal rail submission path where they failed with a verification
exception. On Representation~B, an enabled store rejected the existing
reservation with a verification exception, whereas disabling the store
caused the verifier to re-check the settlement receipt without any
prior-use record, succeeding again because the original transfer
remained settled.

These extra service effects incurred no additional rail settlement.
The admission gate must verify that the payment has a remaining use
before authorizing fresh service (I14).

\subsection{Recovery After Delivery}
\label{sec:lifecycle}
\begin{figure*}[t]
\centering
\includegraphics[width=0.96\textwidth]{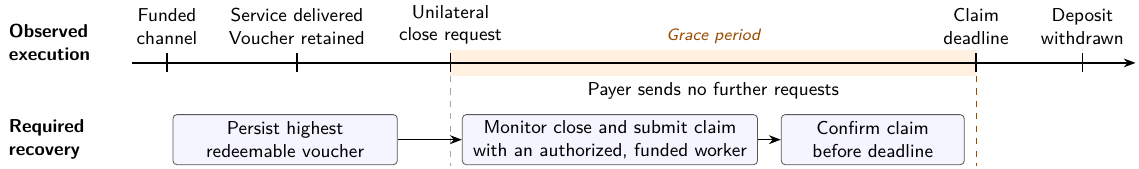}
\caption{Collection timeline for Case \#6 through channel close and
withdrawal. The upper path shows the observed silent-close outcome,
while the lower path shows the independent recovery steps required
before the claim deadline for the voucher to qualify as recoverable
backing $R(t)$.}
\label{fig:recovery-timeline}
\end{figure*}

Case~\#6 tests deferred collection after the payer closes a funded
channel and stops sending requests. After 20 service deliveries covered
by a cumulative voucher, the payer initiated a unilateral close and sent
no further requests throughout the configured grace period. The payer
then withdrew the full deposit, leaving the merchant with zero collected
for the delivered service (Figure~\ref{fig:recovery-timeline}).

Because the tested deployment relied on subsequent payer requests to
trigger collection, no claim was submitted once client traffic stopped,
leaving the valid voucher unclaimed through expiry (I11/I18, R14).

Without an independent executor, the deposit contributed no
recoverable backing under the tested schedule. Under
Equation~\eqref{eq:backing}, the outstanding receivable required
sufficient authorized unsecured exposure $B(t)$ or other backing.

In a companion run configured with an independent collector
(Appendix~\ref{app:artifact}), the collector recovered the full voucher
amount during payer silence, netting approximately 99.4\% for the
merchant after settlement costs.

\subsection{Additional Findings}
\label{sec:settlement}
\label{sec:supporting}
Beyond the six principal cases, our additional assessments examine
credential selection, delivery gates, subscription cancellation, and how
implementations protect and interpret payment evidence
(Table~\ref{tab:cases}).

\paragraphlead{Credential selection (Case~\#7)}
In a controlled sequence involving two principals, a credential manager
assigned one principal's most recently created unbound credential to
the other principal's transaction. The manager must preserve the
authorized principal when selecting a credential (I5, R03).

\paragraphlead{Mandate issuer authority (Case~\#8)}
In a local verifier test, a participant certificate established an
entity's identity without granting certificate-issuing authority,
yet the verifier accepted a mandate signed by a subordinate key
certified through that participant certificate (I1/I7, R06).

\paragraphlead{Resource binding in custom integrations (Case~\#9)}
Two external resources yielded the same challenge identity when the
integration supplied identical authenticated context. Resource-specific
authorization requires the challenge to distinguish the intended
resource (I3, R07).

\paragraphlead{Allowance checks at checkout (Case~\#10)}
The reference checkout integration enforced a delegated spending
allowance against a caller-supplied amount while omitting comparison
against the authoritative order total required by the checkout policy
(I4/I5, R01).

\paragraphlead{Proof reuse at a payment verifier (Case~\#11)}
The verifier repeatedly accepted evidence of one payment across ten
consecutive calls. A test integration delivered fresh service on each
acceptance, producing ten resources for one transfer with no additional
merchant credit. Without prior-use tracking at delivery, the integration
violated its single-use policy (I14).

\paragraphlead{Facilitator trust (Case~\#12)}
When a facilitator reported success without a matching credit in the
modeled ledger, a delivery gate relying on that report released the
resource, whereas a gate requiring independently observed settlement
withheld delivery (I11, R13).

\paragraphlead{Subscription cancellation (Case~\#13)}
Source inspection found readers for revocation state but no exposed
write operation to record cancellations. Although a control populated
with revocation state correctly denied access, the deployment still
lacks an authorized write path to persist user cancellations at runtime
(I18, R15).

\paragraphlead{Payment data in application logs (Case~\#14)}
Source inspection found full payment payloads written to application
logs and a configuration permitting cleartext transport (I9).

\paragraphlead{Packed challenge encoding (Case~\#15)}
In the draft encoding, distinct variable-length field tuples could have
the same packed representation. Impact on challenge acceptance depends
on the integration's input constraints (I8, R07).

\paragraphlead{Output interpretation (Case~\#16)}
A rendering test showed that supplied metadata escaped the enclosing
HTML script boundary, subject to browser controls such as Content
Security Policy (I17).

\paragraphlead{Message verification (Case~\#17)}
The assessed message handler authenticated the bearer credential and
omitted its optional verification step. Policies requiring separate
message authorization need that check at acceptance (I7).

\paragraphlead{Authorization in a reference role (Case~\#18)}
The reference sample returned a fixed success result. An integration
using that result for approval must establish the user's authorization
before acting on it (I7, R06).

\paragraphlead{Fail-open verification (Case~\#19)}
When off-chain signature verification fails for a smart-contract wallet,
a fallback path intended to rely on an auxiliary check (such as
transaction simulation) fails open if that check is disabled. Evaluating
the fallback branch's control flow under that disabled configuration
returned success without establishing wallet authorization (I7, R10).

\paragraphlead{Challenge interoperability (Cases~\#20\textendash{}\#22)}
Two SDKs differed in accepted expiry formats, accepted metadata types,
and the identifiers they derived for equivalent numeric inputs. These
differences affect challenge issuance and matching across components
(I6/I8, R07).

\paragraphlead{Baseline challenge-amount controls}
As a positive baseline control, the assessed challenge-based payment
handlers rejected tampered amounts inside an authenticated challenge. While this check protects the integrity of the amount carried
by the challenge itself, Case~\#2 and Case~\#4 show the separate
requirements to match that amount against an external cart and to track
whether it has already been credited to a balance.

\section{Enforcing Payment Guarantees}
\label{sec:discussion}
The cases in Section~\ref{sec:findings} expose gaps between a component's
local check and the decision that depends on it. To answer RQ3, we use
our baseline and repair controls from Section~\ref{sec:findings} to
identify which facts, state, or actions each decision requires and which
component must supply them.

\subsection{Cross-Case Enforcement Patterns}
Across our principal cases, local checks succeeded even as the overall
payment guarantee failed, pointing to three recurring enforcement gaps.
First, authorization checks validated one prerequisite while omitting the
binding required for the current transition. Thus, the subscription
verifier checked challenge authenticity yet accepted claims without holder
proof (Case~\#1), while the merchant enforced checkout authorization yet
approved a payment below the cart total (Case~\#2). Second, single-use
policies failed whenever prior-use state was missing or fragmented across
accepting paths. Replaying the same payment produced repeated credits or
deliveries without additional rail settlement, whether along a single path
(Cases~\#4, \#5, and~\#11) or across two SDKs sharing a store (Case~\#3).
Third, deferred collection failed when settlement remained passive.
Although the voucher and grace period in Case~\#6 authorized full recovery,
tying claim submission to subsequent payer traffic left the merchant unpaid
once the client fell silent.

\subsection{Authorizing the Current Request}
Whenever a reuse interface skips an earlier operation, it must specify
which security guarantees still require fresh verification. In Case~\#1,
the stored delegation establishes a subscriber's entitlement and the
activation signatures authorize initial activation, yet each subsequent
access request still requires proof of holder control. Verifiers should
therefore require request-bound proof of possession on both activation
and reuse paths, analogous to sender-constrained OAuth
tokens~\cite{rfc9449,rfc8705}. The same principle applies to credential
retrieval, where a credential manager must verify that a stored
credential belongs to the authenticated principal before binding it to a
new transaction (Case~\#7).

Checkout combines two distinct approvals. A processor's success response
confirms only the submitted payment instruction, whereas a fulfillment
receipt must establish that the payment satisfies the merchant's order.
Because the merchant handler in Case~\#2 held the authoritative cart and
issued the receipt, it was responsible for comparing the verified payment
against the cart total. Where a gateway forwards instructions, it must
pass both order and payment context to the downstream approver;
delegated allowance checks similarly require both the authoritative
order total and the user's authorized spending limit (Case~\#10).

\subsection{Enforcing Single-Use Consumption}
\label{sec:enforcement}
\label{sec:consumption-repair}
\label{app:credit-repair}
Once a request is authorized, its execution may also consume a payment
unit. Case~\#3 isolates the core requirement for a shared store, namely
that all components accepting the same unit $q$ within one redemption
domain must resolve to the same consumption record. Our store-level
control shows that a canonical key rejects the second insertion within a
shared domain while keeping separate merchant domains isolated; SDKs can
either compute this canonical key locally (changing only the key of the
existing atomic insertion with no extra round trip) or delegate the
check to a shared redemption service, while keeping resource
authorization as a separate check.

Similarly, the admission interface must distinguish payment confirmation
from a fresh grant to start service. In Case~\#5, returning an existing
settlement receipt caused the handler to initiate a new execution;
instead, only a newly created reservation should authorize a fresh
operation, whereas an existing reservation should identify the original
operation so the handler can coordinate pending work or return its
stored result.

While a canonical key coordinates who can spend a payment unit,
transactional accounting coordinates when the effect commits. For a
top-up (Case~\#4), the handler should verify target-account authorization
separately and commit the invoice consumption record, balance increment,
and receipt in a single durable transaction enforced by a uniqueness
constraint on the domain and invoice pair. This design avoids an extra
database round trip, prevents concurrent double-credits, leaves crashes
before commit unapplied, and lets authorized retries after commit return
the stored receipt. When service execution occurs downstream rather than
inside the accounting transaction, the downstream service can achieve the
same effect bound by committing one execution and its result per
operation identifier, returning the recorded result if the response is
lost and retried.

\subsection{Client-Independent Channel Recovery}
Once a merchant delivers before collecting, the voucher records an
outstanding claim. Its value as backing depends on whether the
deployment can execute that claim within the rail's time bounds.
Case~\#6 places this check at admission. A funded channel whose
collection path relies on another payer request contributes no
recoverable secured value for a silent-payer schedule. The merchant
can admit the request only if other backing or authorized unsecured
exposure covers the delivered value in Equation~\eqref{eq:backing}.

Establishing such a path requires three explicit responsibilities. The
delivery component must persist the highest redeemable voucher before
releasing service, a monitor must detect on-chain close events even after
client traffic stops, and an authorized, funded worker must submit the
claim early enough for rail inclusion or finality. Admission can then
evaluate whether the remaining claim window comfortably exceeds detection
and submission delays before counting the voucher as backing; if that
recovery path later becomes unavailable, coverage for the outstanding
receivable must be reassessed. As confirmed in
the companion run for Case~\#6 (Appendix~\ref{app:artifact}), deploying
an independent collector recovers the full voucher amount during payer
silence, netting approximately 99.4\% after settlement costs.

\subsection{Scope of Verification Results}
Sound enforcement also depends on what a verifier's success signal
actually guarantees. In Case~\#12, a delivery gate that trusted a
facilitator's settlement report released the resource despite no ledger
credit, whereas a gate requiring independently observed settlement
withheld delivery. Relying solely on a facilitator's response therefore
shifts settlement-reporting trust onto the facilitator; deployments that
must tolerate facilitator misbehavior need independent ledger
verification before delivery.

A similar over-reliance appears inside individual implementations when
downstream code assumes a verification pass proves more than it checked.
In Case~\#19, disabling an auxiliary check exposed a smart-contract wallet
fallback that returned success after signature verification failed,
showing that every enabled verification branch must independently
establish authorization. Likewise, authenticating payment metadata does
not make it safe to interpolate verbatim into executable output. As
Case~\#16 shows, a payment-page renderer must still apply encoding
appropriate to the enclosing HTML or script context.

\section{Discussion}
\label{sec:scope}
\paragraphlead{Standardizing lifecycle contracts}
Agentic payment stacks are typically layered, with payment-layer
protocols (x402, MPP, and Solana Pay) focusing on credential verification
and settlement while commerce-layer protocols (AP2, ACP, UCP, and TAP)
govern purchase mandates and checkout sessions. Existing specifications
primarily standardize wire formats and single-hop signature checks,
leaving cross-component security contracts implicit at implementation
boundaries. Closing this gap requires standards and multi-language SDKs
to specify relational contracts explicitly, including canonical
payment-unit identifiers for shared stores, fail-closed holder binding on
reuse paths, and explicit ownership of deferred recovery whenever
delivery precedes settlement.

\paragraphlead{Deployment trade-offs}
Enforcing the designs in Section~\ref{sec:discussion} entails concrete
operational trade-offs. Requiring independent ledger confirmation instead
of trusting a facilitator's report (Case~\#12) strengthens resilience to
facilitator misbehavior at the cost of confirmation latency and
rail-monitoring infrastructure. Standardizing canonical redemption keys
across heterogeneous SDKs (Cases~\#3\textendash{}\#5) couples their
storage schema, although changing only the key of an existing atomic
insertion avoids extra round trips. For deferred channels (Case~\#6),
operating an independent close monitor and funded claim executor adds
key-management and operational overhead; in low-value micropayment
workloads where on-chain submission costs can approach accrued voucher
value, merchants must balance claim frequency against bounded unsecured
exposure $B(t)$ in Equation~\eqref{eq:backing}. By contrast, request-bound
holder proofs and authoritative cart checks (Cases~\#1, \#2, and~\#10)
preserve autonomous human-not-present execution without reintroducing
interactive user approval on every purchase.

\paragraphlead{Relational conformance testing}
Our findings also motivate automated conformance and differential testing
grounded in lifecycle relations rather than isolated request validation.
Because an implementation can pass local unit tests while violating a
composed deployment's guarantees, ecosystem test suites should exercise
cross-SDK redemption over shared stores, silent-close recovery schedules,
and paired negative controls across alternative acceptance branches.
Separating protocol status codes, rail settlements, and application-level
fresh effects in such harnesses allows test suites to catch
cross-component regressions continuously as multi-SDK payment stacks
evolve.

\paragraphlead{Scope and limitations}
While our specification and source reviews span seven protocol families
(Appendix~\ref{app:coverage}), our dynamic experiments target selected
implementations and configurations. Handler runs directly establish
decisions and economic effects at the tested transitions, whereas the
practical impact of conditional integration findings (such as Cases~\#9
and~\#15\textendash{}\#18) depends on downstream application context,
input reachability, and deployment policy. Similarly, the group counts in
Table~\ref{tab:cases} organize observed failure mechanisms rather than
comparative failure rates across ecosystems. Finally, agentic payment
standards and reference SDKs continue to evolve, including fixes already
merged following our disclosure. We therefore emphasize the underlying
\textsc{RelPay} relational model and recurring failure classes rather
than point-in-time bug counts.

\section{Conclusion}
\label{sec:conclusion}
We presented \textsc{RelPay}, a lifecycle relational security framework
that ties 18 payment security invariants to the concrete decisions
governing request authorization, payment consumption, and deferred
recovery. Combining specification and source review across seven protocol
families with targeted experiments, we identified 22 security and
interoperability findings showing how locally valid payment artifacts can
still result in unauthorized access, repeated credits or deliveries, and
uncollected charges. Securing agentic payments therefore requires
enforcing guarantees at the right lifecycle boundaries by verifying
claimant and order authority on every acceptance path, coordinating
canonical prior-use state across all components that can redeem a
payment, and assigning deferred channel recovery to an independent
executor that collects before deadlines even when the payer falls silent.

\bibliographystyle{IEEEtran}
\bibliography{references}
\clearpage
\appendices
\section{Ethics and Disclosure}
\label{app:ethics}
\label{sec:ethics}
\begin{table*}[!b]
\centering\small
\setlength{\tabcolsep}{4pt}
\renewcommand{\arraystretch}{1.08}
\caption{The 15 protocol and implementation refinements. Each check instantiates the referenced common invariants for the selected version, entitlement policy, and trust model.}\label{tab:protocol-invariants}
\begin{tabularx}{\textwidth}{@{}L{.043\textwidth}L{.05\textwidth}L{.095\textwidth}Y@{}}
\toprule
ID & Stage & Common & Refined requirement \\
\midrule
R01 & S1 & I4/I5 & \textit{Checkout/allowance:} relate delegated limits and merchant restrictions to authoritative checkout and user consent. \\
R02 & S1 & I3/I4/I5 & \textit{Mandate/order linkage:} link intent, cart, checkout, and payment evidence to authoritative terms. \\
R03 & S1 & I5 & \textit{Credential ownership:} bind each credential selection explicitly to its authorized account or subject. \\
R04 & S1 & I4/I5/I8 & \textit{Transaction-request consent:} bind recipient, asset, token precision, and instruction semantics to signing intent. \\
R05 & S1 & I5/I8 & \textit{Capability/constraint negotiation:} enforce negotiated authority, constraints, and critical extensions without silent omission. \\
R06 & S2 & I1/I6/I7 & \textit{JWT/certificate verification:} validate required signatures, trust roots, audience, nonce, and validity; reject a missing required verification key. \\
R07 & S2 & I3/I8 & \textit{Challenge scope/encoding:} authenticate required method, intent, request, realm, or resource fields through unambiguous encoding or a trusted association. \\
R08 & S2 & I5/I7 & \textit{Holder proof:} verify claimant or delegation authority on every holder-bound access path, including reused or standing entitlements. \\
R09 & S2 & I3/I6/I8 & \textit{HTTP signatures:} check profile-required covered components, parameters, validity, and replay controls with compatible canonicalization. \\
R10 & S2 & I7 & \textit{Smart-wallet fallback:} validate the required wallet signature or trusted equivalent; reject when verification cannot be completed. \\
R11 & S4 & I14 & \textit{Top-ups/vouchers:} credit each top-up once within its domain; account for newly authorized increments of cumulative vouchers. \\
R12 & S5 & I14/I15/I16 & \textit{Completion/callbacks:} require prescribed payment evidence and success; retries preserve effect uniqueness and the recovery policy. \\
R13 & S5 & I11/I16 & \textit{Settlement/delivery linkage:} bind verification and settlement results to actual value release, including redirects and streams. \\
R14 & S6 & I11/I18 & \textit{Independent claims:} collect voucher-backed value counted as recoverable before the claim deadline without relying on further client traffic. \\
R15 & S6 & I18 & \textit{Subscription cancellation:} verify promised access/debit consequences, the authorized write path, and propagation of cancellation or revocation. \\
\bottomrule
\end{tabularx}
\end{table*}
All experiments ran exclusively against local services, validators,
chain forks, testnet assets, handler fixtures, and payment processor
test environments or mocks. We submitted private disclosure reports to
all affected maintainers; at least one maintainer has already merged
remediation changes addressing a reported verification path, while
coordination with the remaining parties is ongoing. To protect affected
deployments, the public descriptions in this version omit identifying
implementation details.

\section{Experimental Conditions}
\label{app:artifact}
The experiments track the decision or effect at the boundary under
study. Cases~\#1 and~\#2 record verifier acceptance and checkout
approval, respectively. The checkout assessment includes a controlled
processor test (\$50 cart vs.\ \$1 payment instruction) alongside
separate exploratory payment and forwarding tests.

Case~\#3 evaluates two SDK enforcers sharing one store under a single
merchant policy, paired with a store-level control testing a canonical
consumption key. Case~\#4 exercises a top-up handler against a test
session store using a fixed settled-invoice response, and Case~\#5
executes one initial request followed by four replays across all four
representation and store configurations, recording HTTP status codes,
rail settlements, and fresh service effects separately.

Case~\#6 observes channel closure, absence of payer traffic through the
configured grace period, and withdrawal after the deadline. In the
companion run, an independent collector monitored close events with
polling fallback and collected the full voucher amount before the
deadline without further payer requests, yielding a net merchant credit
of approximately 99.4\% after settlement costs.

\section{Invariant Refinements}
\label{app:catalogue}
Table~\ref{tab:protocol-invariants} states the 15 protocol and
implementation refinements. These checks apply Table~\ref{tab:invariants}
to the assessed versions, policies, and trust assumptions.

\paragraphlead{Prior properties}
\emph{Jiang et al.~\cite{jiang2026}.} Related principles appear in
parentheses after each invariant. I1 (P18),
I2 (P10, P14), I3 (P1, P11), I4 (P1, P2, P8), I5 (P7, P11), I6 (P17),
I8 (P9, P12), I9 (P16), I10 (P2), I11 (P4, P5, P8), I12 (P8), I13 (P13),
I14 (P3, P6, P9), I15 (P6), I16 (P4, P5, P15), and I18 (P6, P17).
I7 governs fail-closed enforcement across implementation paths, while I17
addresses output boundaries adjacent to P9 and P14.

\emph{Ling et al.~\cite{ling2026}.} Their x402 properties correspond to
I3 (context binding), I4 (value consistency), I11 (payment integrity),
and I14 (authorization uniqueness), while execution conservation spans
both I11 and I14.

\paragraphlead{Relational probes}
Each refinement determines both the controlled variation and the observed
outcome. Consumption probes (I14) fix $(D,\kappa,q)$ while varying
retries, concurrency, enforcers, or partial failures and count
redemptions, credits, or service effects at the target transition,
whereas recovery probes vary client traffic and claim timing.

\section{Study Coverage}
\label{app:coverage}
Table~\ref{tab:coverage} summarizes the functional scopes, evidence, and
assessed responsibilities examined across the seven protocol families
in our corpus.

\begin{table*}[!t]
\centering\small
\setlength{\tabcolsep}{4pt}
\renewcommand{\arraystretch}{1.12}
\caption{Evidence and enforcement responsibilities across the study corpus.}
\label{tab:coverage}
\begin{tabularx}{\textwidth}{@{}L{.19\textwidth}L{.25\textwidth}Y@{}}
\toprule
Scope & Evidence & Assessed responsibilities \\
\midrule
Delegation and checkout & Specification and source review, local runs, payment processor tests & Holder authority, credential ownership, certificate validation, order amount, and delegated spending limits. \\
Verification and delivery & Specification and source review, controlled integrations & Request and challenge binding, signature checks, payment confirmation, delivery gates, and output encoding. \\
Redemption and accounting & Source review, local and testnet runs & Shared payment identity, single-use redemption, retry behavior, and top-up credit. \\
Lifecycle and recovery & Specification and source review, local and testnet runs & Subscription cancellation, voucher persistence, and collection without further payer traffic. \\
\bottomrule
\end{tabularx}
\end{table*}

\end{document}